\documentclass{article}
\usepackage{arxiv}
\usepackage[T1]{fontenc}
\usepackage{amsmath}
\usepackage{amssymb}
\usepackage{accents}
\usepackage{color}
\usepackage{booktabs}
\usepackage{placeins}
\usepackage{bm}

\usepackage[super,sort&compress]{natbib}
\newcommand{\pp}[2]{\dfrac{\partial #1}{\partial #2}}
\newcommand{\dd}[2]{\frac{d#1}{d#2}}

\renewcommand{\hat}[1]{\widehat{#1}}
\DeclareMathOperator*{\argmin}{arg\,min}
\newcommand{\Ret}{$\mathrm{Re}_\tau$}

\usepackage{scalerel,stackengine}
\stackMath
\newcommand\vwidehat[1]{%
\savestack{\tmpbox}{\stretchto{%
  \scaleto{%
    \scalerel*[\widthof{\ensuremath{#1}}]{\kern.1pt\mathchar"0362\kern.1pt}%
    {\rule{0ex}{\textheight}}%WIDTH-LIMITED CIRCUMFLEX
  }{\textheight}% 
}{2.4ex}}%
\stackon[-6pt]{#1}{\tmpbox}%
}

\newcommand{\oGLstress}{oGL-Stress~}
\newcommand{\oGLmu}{oGL-$\mu$~}

\begin{document}

\title{Data-Free Training of Neural Network Subgrid-Scale Models via Online Optimization of the Germano Identity} 

\author{
Tom Hickling\thanks{University of Bristol, UK, Email: \texttt{tom.hickling@bristol.ac.uk}}
\And
Justin Sirignano\thanks{University of Oxford, UK, Email: \texttt{justin.sirignano@maths.ox.ac.uk}}\\
\And
Jonathan MacArt\thanks{University of Notre Dame, USA, Email: \texttt{jmacart@nd.edu}}
}

\maketitle

\begin{abstract}
This paper works towards addressing two challenges in large-eddy simulation (LES) subgrid-scale (SGS) modeling: (i) how to scale machine learning (ML) SGS models to high Reynolds numbers when generating direct numerical simulation (DNS) training data is computationally intractable, and (ii) how to stabilize dynamic SGS models without \emph{ad hoc} clipping or averaging.
We propose online Germano learning (oGL), a new numerical method for calibrating closure models with a nonlinear dependence on their parameters (including, but not limited to, neural network-based ML-SGS models).
For such models, existing dynamic methods cannot easily be used, and exactly minimizing the Germano identity error at every timestep would be computationally expensive.

oGL optimizes the model parameters online, taking inexpensive stochastic gradient steps on the instantaneous Germano error as the simulation advances, using only the current resolved velocity field, so that they converge towards a minimizer of the Germano error's time average.
The model implicitly averages over its input variables, stabilizing the simulation without \emph{ad hoc} modifications.
In forced homogeneous isotropic turbulence and wall-resolved channel flow, results for local-equilibrium eddy viscosity models are broadly consistent with the dynamic Smagorinsky model, and an anisotropic oGL-trained model outperforms all classical models tested in isotropic turbulence.
The new methodology represents a promising direction for both reducing the data-dependency of ML-SGS models and extending the applicability of the dynamic modeling approach.
\end{abstract}

\section{Introduction}
\subsection{Background}
There is growing interest in using machine learning (ML) to improve the accuracy of large-eddy simulation (LES) subgrid-scale (SGS) models, with several recent applications to a range of flows\cite{Sirignano2020,MacArt2021,Sirignano2023,Hickling2024,Kim2024,Kakka2026}.
However, there is a fundamental obstacle to scaling these ML approaches to engineering-relevant Reynolds numbers: generating reference data with direct numerical simulations (DNS) (and even wall-resolved LES in many cases) will remain computationally intractable for the foreseeable future\cite{Chapman1979,Choi2012,Slotnick2014}.
As a result, it is currently necessary to rely on the ability of ML-SGS models trained on lower Reynolds number data to extrapolate to higher Reynolds numbers and generalize between different flows\cite{Duraisamy2021,Kurz2023,Choi2025,Sanderse2025,Hu2026}.

This paper's principal contribution is using the Germano identity\cite{Germano1991}
to recover useful information from the resolved LES solution \emph{during} the optimization process, thereby opening a pathway to scaling ML-SGS models to high-Reynolds number flows in the future.
We term our new methodology online Germano learning (oGL).
The new method optimizes directly over the Germano identity, allowing the calibration of any nonlinear parametric SGS model (including neural-network-based ML-SGS models).
Rather than relying on the extrapolative properties of the model inputs and architecture, oGL allows ML-SGS models to be trained online at high Reynolds numbers without reference to external training data.

We are not aware of any existing approaches that use the Germano identity in this way---with a few notable exceptions, the Germano identity has received little attention in the ML-SGS literature\cite{Duraisamy2021,Choi2025,Hu2026}.
Previous ML-SGS methods that appeal to the Germano identity tended to fall into one of three broad categories: (A) \emph{a priori} calibrated ML-SGS models that use both grid and test-filtered variables as inputs\cite{Xie2020,Kim2024}; (B) hybrid approaches that maintain the use of a dynamic procedure for part of an ML-SGS model and use a data-driven ML model for other parts\cite{Qi2022}; and (C) approaches that use the Germano identity outside of the optimization process to aid in extrapolating from low to high Reynolds numbers\cite{Cho2024,Nista2025}.

Approaches in categories (A) and (B) both require high Reynolds number training data or ML-SGS models that can extrapolate to orders of magnitude higher Reynolds numbers.
As far as the authors are aware, this has not been robustly demonstrated in academic flows, let alone in industrially relevant contexts.
Approaches in category (C) use the Germano identity as an aid in transferring models learned from high-fidelity data at low Reynolds number to higher Reynolds numbers---this is most relevant to our goals in this paper.
We give two examples of these approaches below. 

\citeauthor{Cho2024}\cite{Cho2024} use a procedure where an ML-SGS model is first trained on target SGS stress data from a filtered low Reynolds number forced homogeneous isotropic turbulent (FHIT) DNS. The model is then used for LES at a higher Reynolds number on a grid that is finer than the target LES grid resolution. This higher Reynolds number LES is then filtered to the target grid resolution, and the Germano identity is used to calculate the SGS stress at the coarse filter size from the filtered flow field and model outputs. This SGS data is added to a database with the low Reynolds number filtered DNS (fDNS) SGS stresses. The model is retrained on this database, and the process is repeated until the target Reynolds number and grid size are reached.
We note that, because the ML-SGS model is trained \emph{a priori} on fixed flow field snapshots, there is no guarantee that the trained model is Germano-optimal when used in \emph{a posteriori} simulations in which the model input distribution is generated by the coupled ML-SGS model/LES system.

\citeauthor{Nista2025}\cite{Nista2025} take a different approach, in which a super-resolution generative adversarial neural network (SR-GAN) is trained on a database of low-Reynolds number DNS data to upsample LES solution snapshots by a factor of two.
They use the Germano identity in \emph{a posteriori} simulations to evaluate scale-similarity model terms and the dynamic Smagorinsky model coefficient from the grid-filtered LES solution and an upsampled LES solution generated by the SR-GAN.
Again, we note that the Germano identity is not used during training, so there is no guarantee that the resulting SR-GAN/LES system is Germano-optimal.

The primary difference between the approaches of \citeauthor{Cho2024}\cite{Cho2024} and \citeauthor{Nista2025}\cite{Nista2025} and our new method is that oGL does not require any high-fidelity training data at all, and due to the inclusion of the Germano identity in the loss function, it ensures that the ML-SGS model minimizes the Germano identity error with the true model inputs as calculated from the coupled ML-SGS model/LES system.
We note that \citeauthor{Novati2021}\cite{Novati2021} also include the Germano identity in their reinforcement learning reward function; however, their approach also requires a target spectrum (calculated from DNS) and so is not free of training data.

The online component of oGL is critical to its future scalability to higher Reynolds numbers.
As with previous online optimization papers by the authors\cite{Hickling2026}, oGL does not require the storage of a training database of solution snapshots---the model parameters are incrementally updated from data at the current timestep, which is then discarded and the process repeated at the next timestep.
A secondary advantage of oGL is that it conditionally averages over the ML-SGS model inputs, stabilizing the resulting model in an analogous way to the use of \emph{ad hoc} averaging in classical dynamic models---all oGL-trained models in this paper were found to be stable without the use of \emph{ad hoc} clipping or constraints on the neural network model outputs.

In the rest of this introduction, we discuss the Germano identity and relevant background, before briefly outlining the contributions of the present paper in more detail.

\subsection{The Germano identity and dynamic SGS modeling} \label{sec:dynamic_models}
The dynamic approach to SGS modeling, introduced 35 years ago in \textit{Physics of Fluids}\cite{Germano1991,Lilly1992}, addresses the core weakness of the static-coefficient Smagorinsky model\cite{SMAGORINSKY1963}, namely that, although theoretically known exactly in homogeneous isotropic turbulence\cite{lilly1966}, the Smagorinsky coefficient requires case-by-case tuning for more-complex flows, in addition to the development of damping functions so as not to corrupt laminar regions. 
The dynamic Smagorinsky model\cite{Germano1991,Lilly1992} computes the Smagorinsky coefficient directly from the resolved velocity field without the need for empirical input. This has a clear parallel to current challenges in scaling machine-learning-based SGS models to high Reynolds numbers, for which empirical training data are not necessarily available.
The dynamic approach has proven to be generalizable beyond local-equilibrium isotropic SGS models, with many published extensions to anisotropic SGS models\cite{Morinishi2001,Wang2005,MARSTORP2009,Agrawal2022}, SGS quantity transport equations\cite{Ghosal1995}, wall modeling\cite{Park2014}, and turbulent combustion\cite{Moin1991,Pitsch2006}.

To derive the Germano identity, consider two filtering operators for a generic variable $\phi$,
\begin{align*}
    \bar\phi(\bm x) &= \int \phi(\bm{x^\prime}) G(\bm x, \bm x^\prime; \Delta) d\bm x^\prime, \\
    \hat\phi(\bm x) &= \int \phi(\bm{x^\prime}) G(\bm x, \bm x^\prime; \hat\Delta) d\bm x^\prime,
\end{align*}
where $G$ is a top-hat filter kernel, characteristic length scale $\Delta$ obtains low-pass filtered fields from unfiltered fields (e.g., DNS), and $\hat\Delta = 2\Delta$ is the commonly applied test-filter scale.
When filtering is carried out implicitly by the LES grid, the kernel of the corresponding filter is unknown. Consistent with convention, we also use $\bar\phi$ to denote grid-filtered LES quantities, where the distinction is unambiguous in context.

Applying the low-pass spatial filter to the Navier-Stokes equations (NSE) and assuming commutativity of the filtering operation with spatial derivatives yields
\begin{equation}
    \pp{\bar u_i}{t} + \pp{\bar u_i \bar u_j}{x_j} = -\pp{\bar p}{x_i} - \pp{\tau_{ij}}{x_j} + \frac{1}{\mathrm{Re}}\pp{^2 \bar u_i}{x_j\partial x_j},
\end{equation}
with the SGS stress given by
\begin{equation}\label{eq:sgs}
    \tau_{ij} = \overline{u_i u_j} - \bar u_i \bar u_j,
\end{equation}
and where we use the Einstein summation convention over repeated indices unless otherwise stated.
It is not possible to calculate the first term in Eq.~\eqref{eq:sgs} from the resolved velocity field $\bar u_i$.

Applying the test filter to the filtered NSE gives
\begin{equation}
    \pp{\hat{\bar u}_i}{t} + \pp{\hat{\bar u}_i \hat{\bar u}_j}{x_j} = -\pp{\hat{\bar{p}}}{x_i} - \pp{\mathcal{T}_{ij}}{x_j} + \frac{1}{\mathrm{Re}}\pp{^2 \hat{\bar u}_i}{x_j\partial x_j},
\end{equation}
where the compound subfilter-scale (SFS) stress tensor is
\begin{equation}\label{eq:sfs}
    \mathcal{T}_{ij} = \vwidehat{\overline{u_i u_j}} - \hat{\bar{u}}_i\hat{\bar{u}}_j.
\end{equation}
The resolved component of the SFS stress tensor, $\mathcal{L}_{ij}$, is given by the Germano identity\cite{Germano1991}
\begin{equation}\label{eq:germano}
    \mathcal{L}_{ij} = 
    \mathcal{T}_{ij} - \hat\tau_{ij} = 
    \vwidehat{\bar u_i \bar u_j} - \hat{\bar u}_i\hat{\bar u}_j.
\end{equation}
$\mathcal{L}_{ij}$ can be directly computed by applying the test filter to quantities calculated from the LES flow field.
This identity enables the formulation of classical SGS dynamic models and also provides an attractive foundation for training machine-learning SGS models without accessing high-fidelity data.

To illustrate how $\mathcal{L}_{ij}$ can be used to close SGS model parameters, we briefly outline the development of the dynamic Smagorinsky model\cite{Germano1991,Lilly1992}.
This is also useful as context for our development of the oGL method later in this paper.

The Smagorinsky model approximates the deviatoric SGS stress tensor as
\begin{equation}\label{eq:dynsmag_sgs}
\displaystyle
\tau^d_{ij} = \tau_{ij} - \frac{1}{3}\delta_{ij}\tau_{kk} \approx -2 C(\bm x, t) \Delta^2 |\bar{S}|\bar{S}_{ij}
\end{equation}
and the deviatoric compound SFS tensor as
\begin{equation}\label{eq:dynsmag_sfs}
\mathcal{T}^d_{ij} = \mathcal{T}_{ij} - \frac{1}{3}\delta_{ij}\mathcal{T}_{kk} \approx -2 C(\bm x, t) \hat{\Delta}^2 |\hat{\bar{S}} | \hat{\bar{S}}_{ij},
\end{equation}
where $\delta_{ij}$ is the Kronecker delta, $|\bar S| = \sqrt{2 \bar S_{ij}\bar S_{ij}}$, and $C(\bm x, t)$ is a Smagorinsky coefficient that is allowed to vary in space and time.

Using Eq.~\eqref{eq:germano} and the Smagorinsky-modeled SGS (Eq.~\eqref{eq:dynsmag_sgs}) and SFS (Eq.~\eqref{eq:dynsmag_sfs}) stress tensors, the deviatoric resolved stress $\mathcal{L}^d_{ij} = \mathcal{L}_{ij} - \frac{1}{3}\delta_{ij}\mathcal{L}_{kk}$ is modeled as 
\begin{align}
\mathcal{L}^d_{ij}  &= 2 M_{ij},
\text{\quad where\quad} \nonumber \\
M_{ij} &= \frac{1}{2}\left(\mathcal{T}^d_{ij} - \vwidehat{\tau^d_{ij}}\right) \approx -C(\bm x, t) \hat\Delta^2 |\hat{\bar{S}}| \hat{\bar{S}}_{ij} + \vwidehat{C(\bm x, t) \Delta^2 |\bar{S}|\bar{S}_{ij}}. \label{eq:dyn_smag_L}
\end{align}
In the Germano approach, the optimal instantaneous Smagorinsky coefficient is then given by the non-local optimization problem as solved in the dynamic localization model of \citeauthor{Ghosal1995}\cite{Ghosal1995},
\begin{equation}\label{eq:ghosal_Cs}
C(x, t) = \argmin_{c(x,t)}\ \int_\Omega\left\|\mathcal{L}^d_{ij} - 2\left(-c(x, t) \hat\Delta^2 |\hat{\bar{S}}| \hat{\bar{S}}_{ij} + \vwidehat{c(x, t) \Delta^2 |\bar{S}|\bar{S}_{ij}}\right)\right\|^2_F\ dx,
\end{equation}
where $c(x,t)$ is the trial coefficient field on domain $\Omega$, and $C(x,t)$ is the coefficient field that minimizes the Germano identity error.
Calculating $C(x,t)$ in this way is computationally expensive\cite{Meneveau1996} as it requires the solution of a globally coupled Fredholm integral equation at every timestep, although the approximate formulation of \citeauthor{Piomelli1995} does ameliorate this\cite{Piomelli1995}.
Despite the consistent solution of Eq.~\eqref{eq:ghosal_Cs}, $C(x,t)$ still needs to be constrained to be positive for stability when used with a local-equilibrium-type SGS model. 

The non-local solution of Eq.~\eqref{eq:ghosal_Cs} can be avoided by moving $c(x,t)$ outside of the filter in the second term of Eq.~\eqref{eq:ghosal_Cs}~\citep{Lilly1992} and neglecting the fact that
\begin{equation}
    \vwidehat{c(x, t) \Delta^2 |\bar{S}|\bar{S}_{ij}} \neq
    c(x, t) \vwidehat{ \Delta^2 |\bar{S}|\bar{S}_{ij}}.
\end{equation}
This results in an easily solved local least-squares problem for the Smagorinsky coefficient at each grid point,
\begin{equation}\label{eq:lilly_Cs}
C(\bm x, t) = -\frac{1}{2}\frac{\mathcal{L}_{ij}M_{ij}}{M_{kl}M_{kl}}(\bm x, t).
\end{equation}
Using Eq.~\eqref{eq:lilly_Cs} without any form of stabilization or regularization usually results in regions of the flow appearing where $C(x,t)$ is negative for extended periods of time, resulting in excessive backscatter, and eventually a divergence of the total energy.
\citeauthor{Lilly1992}\cite{Lilly1992} notes that locally very large values of $C(x,t)$ can also appear, again causing stability issues.
Therefore, it is common to clip $C(x,t)$ so that it is bounded between 0 and an \emph{ad hoc} maximum value.

A more rigorous (but less general) solution to this challenge is to average the numerators and denominators of Eq.~\eqref{eq:lilly_Cs} over homogeneous directions of the flow\cite{Germano1991,Moin1991}.
For homogeneous isotropic turbulence (HIT), all three directions are averaged over, leading to a constant-in-space, global $C(\cdot,t)$, given by
\begin{equation}\label{eq:dyn_hom}
    C(\cdot, t) = -\frac{1}{2}\frac{\left<\mathcal{L}_{ij}M_{ij}\right>}{\left<M_{kl}M_{kl}\right>}(\cdot, t).
\end{equation}
This is the correct minimizer of Eq.~\eqref{eq:ghosal_Cs} under the assumption of a spatially uniform coefficient---$c(\cdot,t)$ can be moved outside the filter when it is constant in space.
For channel flow, $C(x,t)$ only varies in the non-homogeneous direction $y$ and is averaged over the wall-parallel directions $x$ (streamwise) and $z$ (spanwise):
\begin{equation}\label{eq:dyn_channel}
    C(y, t) = -\frac{1}{2}\frac{\left<\mathcal{L}_{ij}M_{ij}\right>_{xz}}{\left<M_{kl}M_{kl}\right>_{xz}}(y, t).
\end{equation}
The spatial averaging approach cannot be used for more complex engineering-relevant geometries that do not have a homogeneous direction. 

Instead of optimizing against the resolved \emph{stress} (as in the usual tensor-level Germano identity, Eq.~\eqref{eq:germano}), it is also possible to derive a Germano-like identity for the resolved \emph{force}\cite{Morinishi2002}.
Assuming commutation of the test-filter and the spatial derivatives (which is not done in the original paper\cite{Morinishi2002}), this results in a non-local optimization problem analogous to \eqref{eq:ghosal_Cs},
\begin{equation}\label{eq:morinishi_Cs}
    C(x, t) = \argmin_{c(x,t)}\int_\Omega\ \left\| \pp{}{x_j}\left[\mathcal{L}^d_{ij} - 2\left(-c(x, t) \hat\Delta^2 |\hat{\bar{S}}| \hat{\bar{S}}_{ij} + \vwidehat{c(x, t) \Delta^2 |\bar{S}|\bar{S}_{ij}}\right)\right]\right\|^2_F\ dx.
\end{equation}
\citeauthor{Morinishi2002}\cite{Morinishi2002} observed that a dynamic SGS modeling approach based on this vector-level Germano identity results in simulations that are less sensitive to grid resolution.
More recent analysis\cite{Toosi2021} indicates that the vector-level Germano identity and the exact SGS modeling residual are closely correlated, and suggests that the vector-level Germano identity should be the preferred optimization target for future dynamic SGS modeling efforts.
These conclusions are reinforced by the success of vector-level Germano identity-based grid adaptation\cite {Toosi2020}.
Despite this, the vector-level Germano identity has not received wide uptake from the dynamic SGS modeling community---the optimization problem Eq.~\eqref{eq:morinishi_Cs} is no easier than the dynamic localization model optimization problem in Eq.~\eqref{eq:ghosal_Cs} for the tensor-level Germano identity~\cite{Ghosal1995}.
For models that are nonlinear in their parameters, such as neural networks, the corresponding minimization problem has no closed-form or linear solution. 
Solving it exactly at every timestep would require an iterative nonlinear optimization over the whole domain, which would be prohibitively expensive; oGL is a numerical method designed to avoid this.

The classical dynamic methods discussed in this section are generally only used to recalibrate spatiotemporally varying SGS model coefficients at individual LES timesteps.
Due to the optimization methods used, these coefficients must furthermore have a linear dependence on the SGS model's parameters.
Applying the classical dynamic methods to complex geometries is also difficult, as averaging over homogeneous directions is not available.
In contrast, oGL is capable of optimizing nonlinear local-equilibrium model parameters to minimize the time-average of the Germano identity error (the term inside the $\argmin$ in Eq.~\eqref{eq:ghosal_Cs}) at the solution's statistically stationary state rather than at every timestep.
oGL conditionally averages over the model inputs, and so does not require the existence of homogeneous directions in the flow under consideration.

\subsection{Contributions of this paper}
The contributions of this paper are as follows:
\begin{enumerate}
\item We introduce online Germano learning (oGL), which calibrates the parameters of any nonlinear parametric SGS model for which a Germano-type identity can be derived. 
It does so by taking stochastic gradient steps on the time-averaged Germano identity error, using only the resolved LES field at the current timestep. 
This avoids the cost of exactly minimizing the Germano error at every timestep for nonlinear models.
The method is formulated for both the tensor- and vector-valued Germano identity errors and for arbitrary model inputs, outputs, and parameters. 
Being an online method, oGL does not suffer from the challenges associated with storing a large database of training data---even when the training data is at LES resolution levels, doing so can be impractical when the mesh sizes are large~\cite{Ashton2025}.
\item We show that oGL-trained models are stable without \emph{ad-hoc} clipping or limiting of the model output. This is due to a conditional averaging over the model inputs, in the same way that classical averaging-stabilized dynamic approaches in effect provide outputs based on inputs that are conditionally averaged over inhomogeneous spatial directions.
In contrast to the classical approach, oGL does not \emph{ad-hoc} average the model inputs; the averaging occurs by construction in the SGS model optimization process.
\item We demonstrate oGL on forced homogeneous isotropic turbulence ($Re_\lambda = 200$) and wall-resolved channel flow ($Re_\tau = 395$ and $544$). For FHIT, an oGL-trained anisotropic model outperforms the classical models, and for channel flow we show that oGL-trained eddy viscosity models are capable of performing on par with the standard dynamic Smagorinsky model.
\item In channel flow simulations, we find that a lower Germano identity error does not guarantee a more accurate solution, and also that using a vector-level Germano identity-based objective function results in better \emph{a posteriori} performance than the tensor-level identity.
\end{enumerate}

The method differs from existing work in two ways. 
First, classical dynamic models\cite{Germano1991,Lilly1992,Ghosal1995} recompute a coefficient at each timestep, stabilized by averaging over homogeneous directions (limiting their applicability to geometrically complex, engineering-relevant flows), or by short-time Lagrangian averages\cite{Meneveau1996}, which remove that requirement but still recompute the coefficient at each timestep. 
These classical methods cannot calibrate models with a nonlinear dependence on their parameters. 
Second, previous ML-Germano approaches only use the Germano identity outside of the optimization process (either as a data preprocessing tool\cite{Cho2024}, or only in \emph{a posteriori} simulations\cite{Nista2025}), whereas oGL uses the Germano error as the training objective, resulting in a coupled model/solver system that is in some sense Germano-optimal given the model form and inputs. 
Third, previous ML-Germano approaches also still require the use of a database of high-resolution reference data (albeit at the same low Reynolds numbers that non-Germano approaches would need).

In the next section of this paper, we present the oGL methodology. We then discuss two initial applications of oGL: forced homogeneous isotropic turbulence (FHIT) and turbulent channel flow.

\section{Methodology}
\subsection{Germano identity-based objective functions}
Mimicking classical dynamic modeling approaches, we model both $\tau_{ij}$ and $\mathcal{T}_{ij}$ with the same (for now generic) ML-SGS model $m(\bar{q}, \Delta;\,\theta)$,
\begin{equation}
\tau^d_{ij} \approx m_{ij}\left(\bar{q}, \Delta; \theta\right)
\text{\quad and\quad}
\mathcal{T}^d_{ij} \approx m_{ij}\left(\hat{\bar q}, \Hat{\Delta}; \theta\right).
\end{equation}
The ML-SGS model parameters $\theta$ are common to both filter levels.
The inputs on the grid-filtered flow field are given by $\bar q$, and the inputs on the compound filtered flow field are given by $\hat{\bar q}$.
Using Eq.~\eqref{eq:germano}, we define an \emph{instantaneous tensor-level Germano identity error} (tensor-GIE) based on the current instantaneous flow field and model outputs as
\begin{equation}\label{eq:instant_loss}
    J_T^\prime(t;\,\theta) = \int_\Omega w(\bm x)\left\| \mathcal{L}^d_{ij} -\left[m_{ij}\left(\hat{\bar q}, \hat\Delta; \theta\right) - \vwidehat{m_{ij}\left(\bar q,\Delta; \theta\right)}\right]\right\|^2_F d\bm x,
\end{equation}
where $w(\bm x)$ is an (optional) spatially varying weighting function that can be used to sensitize the objective function to specific sections of the flow.
We use $w(\bm x) = 1/\Delta(\bm x)^3$, which, when discretized, corresponds to a pointwise sum.
For meshes with only cross-stream ($y$) nonuniformity, this is equivalent to the residual weighting by the inverse wall-normal mesh spacing (applied to channel flow) of \citeauthor{Morinishi2002}\cite{Morinishi2002}.

By taking the divergence of Eq.~\eqref{eq:germano} we can also define an \emph{instantaneous vector-level Germano identity error} (vector-GIE) as
\begin{equation}\label{eq:instant_div_loss}
    J_V^\prime(t;\,\theta) = \int_\Omega w(\bm x)\left\| \pp{}{x_j}\left(\mathcal{L}^d_{ij} -\left[m_{ij}\left(\hat{\bar q}, \hat\Delta; \theta\right) - \vwidehat{m_{ij}\left(\bar q,\Delta; \theta\right)}\right]\right)\right\|^2 d\bm x.
\end{equation}

Equation~\eqref{eq:instant_loss} can be viewed as a generalization of the dynamic localization model approach\cite{Ghosal1995} (Eq.~\eqref{eq:ghosal_Cs}) to general model inputs, outputs, and parameters. Equation~\eqref{eq:instant_div_loss} can be viewed as a generalization of the vector-level approach (Eq.~\eqref{eq:morinishi_Cs}) of \citeauthor{Morinishi2002}\cite{Morinishi2002}.

\subsection{Online optimization of SGS model parameters over the Germano loss function}
Our approach is to optimize the SGS model parameters $\theta$ by minimizing the time-average loss function
\begin{equation}\label{eq:average_loss}
    J(\theta) = \lim_{t' \rightarrow \infty}\frac{1}{t'}\int^{t'}_{0}J^\prime(t; \theta)\ dt,
\end{equation}
where $J'(t;\theta)$ can equally be either $J'_T(t,\theta)$ from the tensor-GIE in Eq.~\eqref{eq:instant_loss}, or $J'_V(t,\theta)$ from the vector-GIE in Eq.~\eqref{eq:instant_div_loss}.
The model parameters are updated using the gradient flow
\begin{equation}\label{eq:oGL}
    \dd{\theta}{t} = - \alpha(t)\ \nabla_\theta J^\prime(t;\theta),
\end{equation}
where $\alpha(t)$ is the learning rate at time $t$, and $\nabla_\theta J^\prime(\theta)$ is the gradient of the instantaneous Germano loss(Eq.~\eqref{eq:instant_loss}) with respect to $\theta$.
$\nabla_\theta J^\prime(t;\;\theta)$ can be calculated by simply back-propagating over Eq.~\eqref{eq:instant_loss}, or by using the adjoint of the test-filter $\vwidehat{m_{ij}\left(\bar q; \theta\right)}$ (and the derivative if Eq.~\eqref{eq:instant_div_loss} is used) along with back-propagation only over the evaluations of $m_{ij}(\bar q, \Delta; \theta)$ and $m_{ij}(\hat{\bar q}, \widehat{\Delta}; \theta)$.
These approaches are formally identical even if their implementation differs.
Although the latter is likely more computationally efficient, the former is more expediently implemented and verified and hence is used in this work.

Crucially, oGL is an \emph{online} method: the model parameters $\theta$ are updated in parallel to the time-advancement of the LES solution, \textit{evaluating the objective function using only the instantaneous resolved flow field}, which is then discarded as both the simulation and ML-SGS model optimization proceed.
The benefits of the method's online nature are that there is no requirement to store a large training database, and that the model is optimized on the distribution of inputs generated by the coupled model-solver-optimizer system, i.e., precisely for the flow being simulated.

In the uncoupled case (i.e., where the model $m_{ij}(\bar q;\ \theta)$ is not used to evolve the flow field) oGL will provably converge to a local minimum of $J(\theta)$ as long as $\alpha(t)$ satisfies the~\citeauthor{Robbins1951}\cite{Robbins1951} conditions:
\begin{equation}
    \int_0^\infty\alpha(t)dt = \infty\quad \text{and}\quad \int_0^\infty \alpha(t)^2\ dt < \infty.
\end{equation}
In this paper, we use learning rate schedules of the form 
\begin{equation}\label{eq:decay}
    \alpha(t) = \frac{\alpha_0}{1 + \alpha_1 t},
\end{equation}
where $\alpha_0$ is the initial learning rate at $t=0$, and $\alpha_1$ controls how fast the learning rate decays.
We set $\alpha_0$ to as large a value as possible while still retaining robustness, and $\alpha_1$ based on the desired time taken for $\alpha(t)$ to decay by one order of magnitude (generally chosen as some multiple of a meaningful flow timescale, e.g., the domain flow-through time).

\subsection{Neural-network SGS models}
We restrict our attention to two forms of the neural network SGS model.
As mentioned at the end of Section~\ref{sec:dynamic_models}, classical dynamic approaches are not able to optimize neural network models (or any other kind of nonlinear parametric SGS model) as they recompute the coefficient every timestep rather than tuning an evolving, yet enduring model parameterization. The latter is required in order to minize the time-average of the Germano identity error at the flow's statistical steady state, as oGL uniquely achieves.

The first model form we consider is a scalar neural network Smagorinsky coefficient,
\begin{equation}\label{eq:nn_Cs}
    m_{ij}\left(\bar{q},\Delta; \theta\right) = -2h(\bar q; \theta)\Delta^2|\overline{S}|\,\overline{S}_{ij},
\end{equation}
where $h(\bar q; \theta)$ is a scalar-valued neural network, $\bar q$ are grid-filtered model inputs, and $\theta$ are the neural network parameters.
We refer to Eq.~\eqref{eq:nn_Cs} as ``oGL-$\mu$.''

The neural network is evaluated at each grid point, with inputs given by the independent dimensionless invariants of the velocity gradient tensor\cite{Pope1975,Lund1993} $\bar{q} = \lbrace I_1,\,\dots,\, I_6\rbrace^\top$, where
\begin{equation}\label{eq:nn_inputs}
     \begin{aligned}
        I_1 &= \frac{\overline{S}_{ij}\overline{S}_{ji}}{\left\Vert \nabla u \right\Vert_F^2 + \epsilon},
        \quad  &I_2 &= \frac{\overline{S}_{ij}\overline{S}_{jk}\overline{S}_{ki}}{\left\Vert \nabla u \right\Vert_F^3 + \epsilon},
        \quad &I_3&= \frac{\overline{R}_{ij}\overline{R}_{ji}}{\left\Vert \nabla u \right\Vert_F^2 + \epsilon},\\
        I_4 &= \frac{\overline{S}_{ij}\overline{R}_{jk}\overline{R}_{ki}}{\left\Vert \nabla u \right\Vert_F^3 + \epsilon},
        \quad &I_5 &= \frac{\overline{S}_{ij}\overline{S}_{jk}\overline{R}_{kl}\overline{R}_{li}}{\left\Vert \nabla u \right\Vert_F^4 + \epsilon},
        \quad &I_6 &= \frac{\overline{S}_{ij}\overline{S}_{jk}\overline{R}_{kl}\overline{R}_{lm}\overline{S}_{mn}\overline{R}_{ni}}{\left\Vert \nabla u \right\Vert_F^6 + \epsilon}.
    \end{aligned}
\end{equation}
where $R_{ij} = \frac{1}{2} (\nabla_j u_i - \nabla_i u_j)$ is the antisymmetric component of the velocity gradient tensor, $\|\nabla u\|_F$ is the Frobenius norm of the velocity gradient tensor, and $\epsilon$ is a small parameter added for stability in regions where $\|\nabla u\|_F = 0$.
These inputs are rotation- and scale-invariant and, being dimensionless, ensure that the modeled SGS stress has the correct physical units. 
$h(\bar q; \theta)$ is a scalar-valued neural network output given by
\begin{align}\label{eq:nn_arch}
    z_1 &= \mathrm{ELU}(W_1 \bar q + b_1)\notag\\
    z_2 &= \mathrm{ELU}(W_2 z_1 + b_2)\notag\\
    z_G &= \sigma(W_G \bar q + b_G)\\
    z_3 &= z_G \odot z_2\notag\\
    h &= C_{out} (W_3 z_3 + b_3),\notag
\end{align}
where $W$ denotes a weight matrix, $b$ denotes a bias vector, $\mathrm{ELU}(\cdot)$ is the element-wise exponential linear unit, and $\sigma(\cdot)$ is the element-wise sigmoid function.
We adjust the output scaling $C_{out}$ on a simulation-by-simulation basis so that $|W_3 z_3 + b_3|$ is on the order of 1, and use $H = 25$ hidden units unless otherwise stated.
We note that this network/SGS model architecture does not restrict the eddy viscosity to be positive---this is in contrast to standard dynamic approaches, which would apply \emph{ad hoc} clipping (or other constraints) to ensure $h(\bar{q}; \theta)$ is positive.

We also test a more expressive ML-SGS closure that models the anisotropic stress tensor through a reduced tensor basis\cite{Pope1975,Ling2016}.
This model uses the same rotation- and scale-invariant inputs (Eq.~\eqref{eq:nn_inputs}) and neural network architecture (Eq.~\eqref{eq:nn_arch}) as the oGL-$\mu$ model, but obtains the neural network output as a 2-element vector $h_{aniso}(\bar q; \theta) = [h_1(\bar q; \theta),\ h_2(\bar q; \theta)]^\top$.
The SGS stress is then modeled as
\begin{equation}\label{eq:nn_stress}
    m_{ij}(\bar q,\ \Delta; \theta) =-2\Delta^2 h_1|\bar{S}|\,\bar{S}_{ij}
    + \Delta^2 h_2\left(\bar S_{ik}\bar R_{kj} - \bar R_{ik}\bar S_{kj}\right).
\end{equation}
We refer to this as the ``oGL-Stress'' model.

\subsection{oGL implementation and solution procedure}
In practice, updating the model parameters $\theta$ every timestep is inefficient because it re-evaluates the loss and recalculates the model gradients.
As consecutive timesteps are highly correlated, there is little benefit to this more frequent updating.
We instead update the model every $N_{opt}$ timesteps, discretizing Eq.~\eqref{eq:oGL} with a simple first-order Euler method as 
\begin{equation}
\theta_{k+1} = \theta_k - \alpha(t)N_{opt}\Delta t \nabla_\theta J'(t; \theta),
\end{equation}
where $k$ is the optimization iteration index.
This parameter update formula corresponds to stochastic gradient descent (SGD) with correlated samples in a non-online setting and is trivial to extend to more advanced optimizers such as RMSprop\cite{Tieleman2012}.
We use $N_{opt}=10$ for all cases in this paper.
We found this to be a reasonable middle ground between updating the parameters every step (which incurs an extra cost from the parameter update calculation), and larger values of $N_{opt}$, which risk instability during the initial stages of training---a bad gradient update with a large initial learning rate can (transiently) cause excessive backscatter. With a large $N_{opt}$, this can destabilize the simulation before it is corrected in subsequent parameter updates.

Model parameters are randomly initialized with PyTorch's default initialization except for the output layer---to ensure stability in the early stages of training, $W_3$ and $b_3$ are set to 0, giving an initial network output of $h=0$.
When this is not done, there is the risk that with larger values of $C_{out}$, the newly initialized network will predict excessive backscatter and cause the simulation to diverge in the early stages of training.

Finally, we note that oGL is straightforward to implement in existing flow solvers even where these were not designed with ML method development in mind.
The only requirement is that the solver can be linked to an ML library to provide neural network evaluation and backpropagation tools.
The examples presented in this paper were simulated and optimized with \emph{NGA}, a high-order, semi-implicit, Fortran 90-based CFD solver for low-Mach number turbulent reacting flows\cite{Desjardins2008,MACART2016}. oGL was implemented within the \emph{NGA} framework using \textit{LibTorch}, the C++ frontend for the \textit{PyTorch} machine learning package\cite{Paszke2019}.
The additional cost of oGL is one test-filtering operation and one forward and backward pass of a small network every $N_\mathrm{opt}$ timesteps. 
We do not report wall-clock overhead, because the LibTorch-based implementation used here is not optimized to the same level as the rest of the solver.

\subsection{Discussion of the methodology}
The proposed method can be viewed in one of two ways: (i) as a method for the online optimization of neural-network SGS models without the need to access high-fidelity training data; or (ii) as a method for enabling the stabilization of dynamic SGS models by allowing the model output to be conditionally averaged in space and time over arbitrary inputs decided by the user when formulating the model. 
As well as physically and dimensionally correct flow quantities (such as the inputs in this paper), other inputs could include wall distance or some other suitable metric of boundary-layer position in complex geometry 3D wall-bounded flows, or transported (modeled) SGS quantities.
The space-time averaging over model inputs is in contrast to the existing global dynamic approaches\cite{Ghosal1995,Morinishi2002}, which would correspond to optimizing $\theta$ to a minimum at each time instant.

We expect the method to scale well to high Reynolds numbers due to its online nature. 
We use ``online'' to mean that the model update is only dependent on the resolved flow field \emph{at the current timestep}.
This means that oGL does not come with the excessive cost of storing a large database of solution snapshots for training on.
Another advantage of online training is that the model is optimized over the same input distribution that it will see in \emph{a posteriori} simulations (without oGL training).
This is in contrast to other approaches\cite{Cho2024}, where the model is trained \emph{a priori} on a database of flow field snapshots---which will not necessarily have the same distribution of model inputs as will be generated when the model is coupled into a solver. (We highlight that this is different from the \emph{a priori}/\emph{a posteriori} gap addressed by physics-constrained ML-SGS model training, as oGL does not optimize directly over the entire LES solution).

The oGL method is designed for flows that converge to a statistically steady state.
This is not a significant limitation for engineering applications, because most engineering quantities of interest from turbulence-resolving simulations take the form of time-average statistics calculated at the ergodic state.
Although extending the oGL approach to transient flows such as decaying homogeneous isotropic turbulence would be simple, this would result in an iterative approach that requires storage of a database of solution snapshots.

Another limitation of the proposed approach is that, with the present inputs, it assumes a sort of scale similarity---velocity gradient tensors with the same shape will give the same neural network outputs, irrespective of the velocity gradient tensor magnitude.

The Germano identity is a model-consistency condition, so oGL requires suitable physical priors to be built into the model design to give sensible results (which is why our model forms in Eqs.~\eqref{eq:nn_Cs} and \eqref{eq:nn_stress} closely mimic classical Smagorinsky models).
The ability of oGL to train more complex models such as those based on convolutional neural networks has not been investigated in this paper.

We also remark that, in common with \emph{a priori} neural-network SGS model training approaches, oGL provides no way of assessing the effects of the model on the time-average solution---while we can reduce the tensor-level or vector-level GIE, this comes with no guarantee that the optimized SGS model will result in a more accurate solution, particularly when important SGS scales are not resolved on the LES grid.
This is a challenging optimization problem due to the chaotic nature of turbulent flows; readers are referred to~\citeauthor{Hickling2026}\cite{Hickling2026} for more information.

\section{Results}
In this section, we demonstrate the computational feasibility of oGL in two flows: forced homogeneous isotropic turbulence (FHIT) at $Re_\lambda = 200$ and wall-resolved turbulent channel flow at $Re_\tau = 395$ and $544$. 
We assess the method against three criteria: (i) whether the online optimization reduces the Germano identity error and its gradient converges; (ii) whether the resulting closures give stable simulations without clipping or constraints on the model output; and (iii) whether the time-averaged statistics from the \emph{a posteriori} LES are consistent with the dynamic Smagorinsky model and the reference DNS. 
We do not seek to outperform the dynamic Smagorinsky model in this paper---given that both it and \oGLmu are local-equilibrium eddy viscosity models, any improvements would have to come from integrating oGL with a broader class of non-equilibrium and/or anisotropic SGS models.
We also use the channel flow cases to examine how the Germano identity error and form (i.e., vector- versus tensor-level) relate to the accuracy of the resulting solution.

\subsection{LES of forced homogeneous isotropic turbulence}
As a first test case, we consider forced homogeneous isotropic turbulence (FHIT) at a Taylor-scale Reynolds number of $\mathrm{Re}_\lambda = 200$ on a triply-periodic $(2\pi)^3$ domain. Following \citeauthor{Nista2025}\cite{Nista2025}, the simulations use divergence-free forcing (along the lines of \citeauthor{Eswaran1988}\cite{Eswaran1988}) on all modes with a spherical wavenumber $\kappa \leq 3$. 
We carried out simulations using both the oGL-$\mu$ (Eq.~\eqref{eq:nn_Cs}) and oGL-Stress (Eq.~\eqref{eq:nn_stress}) models, both with the tensor-level GIE objective function in Eq.~\eqref{eq:instant_loss}. 
All FHIT simulations (including with oGL) were run from a quiescent initial state, and $\alpha_1$ was set such that $\alpha(t)$ would decay by one order of magnitude in 100 time units. 
The LES simulations were carried out on a $32^3$ point grid, corresponding to an aggressive $16\times$ coarsening from our validation DNS simulations on a $512^3$ point grid (with a resulting grid-spacing of 0.3 Kolmogorov microscales).
The oGL model parameters were updated by standard SGD. 

\begin{figure}
    \centering
    \includegraphics[width=0.8\linewidth]{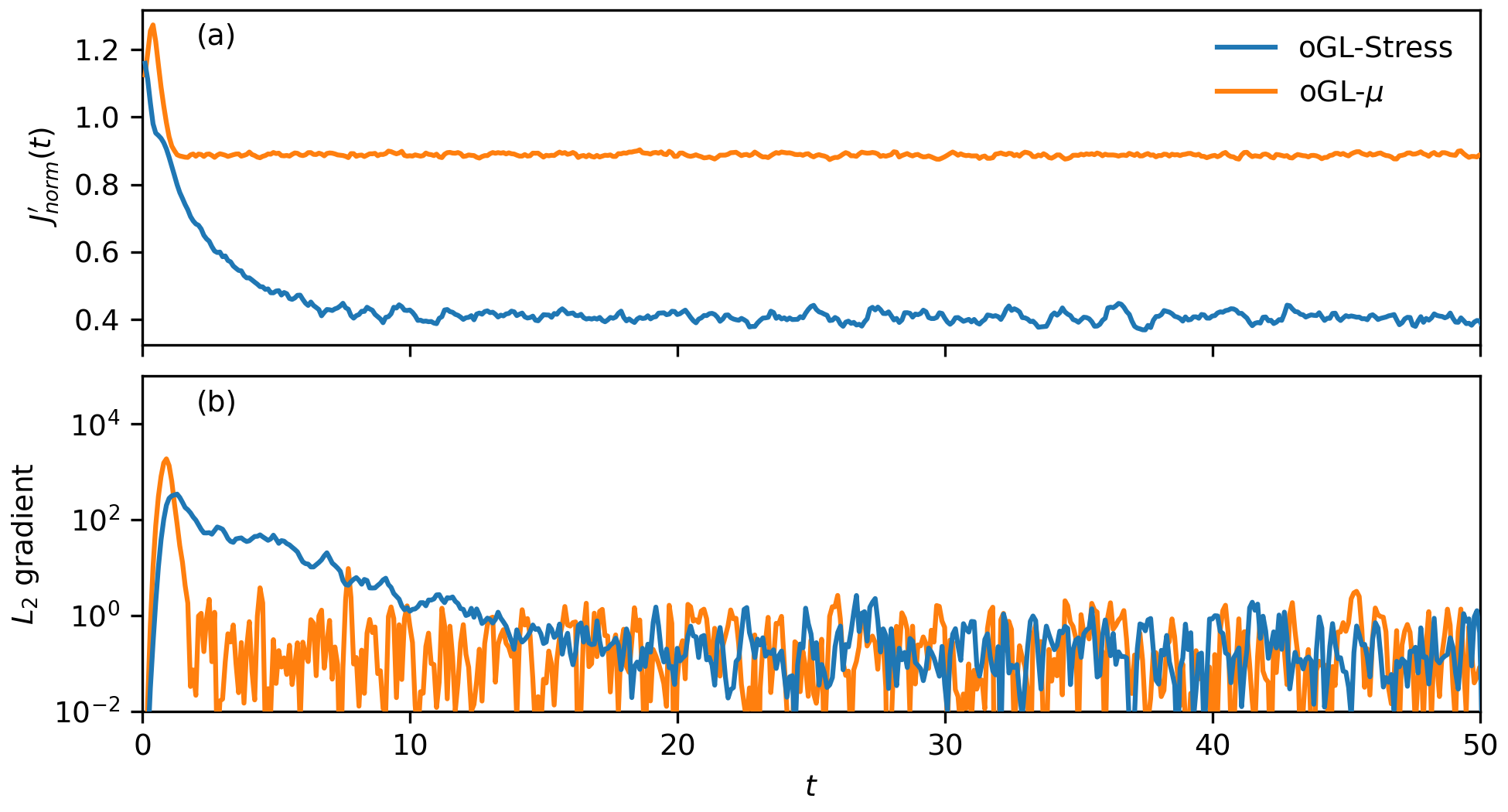}
    \caption{Training progress of oGL models in LES of $\mathrm{Re}_\lambda=200$ FHIT on a $32^3$ grid. (a) Normalized loss, Eq.~\eqref{eq:fhit_normJ}; (b) L2-norm of the oGL model gradient $\nabla_\theta J^\prime(t)$.}
    \label{fig:fhit_loss}
\end{figure}

Both the \oGLmu and \oGLstress models were effective at reducing the tensor-GIE objective function. 
This is shown in Fig.~\ref{fig:fhit_loss} where the normalized instantaneous tensor-GIE estimate 
\begin{equation}\label{eq:fhit_normJ}
    J'_{norm}(t) = \frac{J'(t)}{\mathcal{L}_{ij}(t)\mathcal{L}_{ij}(t)}
\end{equation}
(with $J'(t)$ given by Eq.~\eqref{eq:instant_loss}) is reduced by approximately 10\% for the \oGLmu model and 60\% for the \oGLstress model.
These plots only show the initial stages of the simulations---this is because the oGL models converged to their optima (as demonstrated by the three to four orders of magnitude reduction in the L2-norm of the gradient in Fig.~\ref{fig:fhit_loss}b) on a shorter timescale than was needed to gather statistics.
Note that the $L_2$ norm of the model gradient shown in Fig.~\ref{fig:fhit_loss}b is not expected to converge to 0 due to noise in the objective function arising from the turbulent fluctuations in the flow field.

To validate the oGL models, snapshots from the DNS simulations were filtered with a $16\Delta x_{DNS}$ box filter ($\Delta x_{DNS}$ being the DNS grid size). 
To provide a baseline for comparisons, we also carried out LES simulations on the $32^3$ grid with no SGS model, the dynamic Smagorinsky SGS model (with the Smagorinsky coefficient given by the Lilly formula\cite{Lilly1992} with a full-domain averaged numerator and denominator, as in Eq.~\eqref{eq:dyn_hom}), and the standard Smagorinsky model\cite{SMAGORINSKY1963} with a fixed $C_s = 0.17$, the theoretical value of $C_s$ for HIT\cite{lilly1966}.

\begin{figure}
    \centering
    \includegraphics[width=0.99\linewidth]{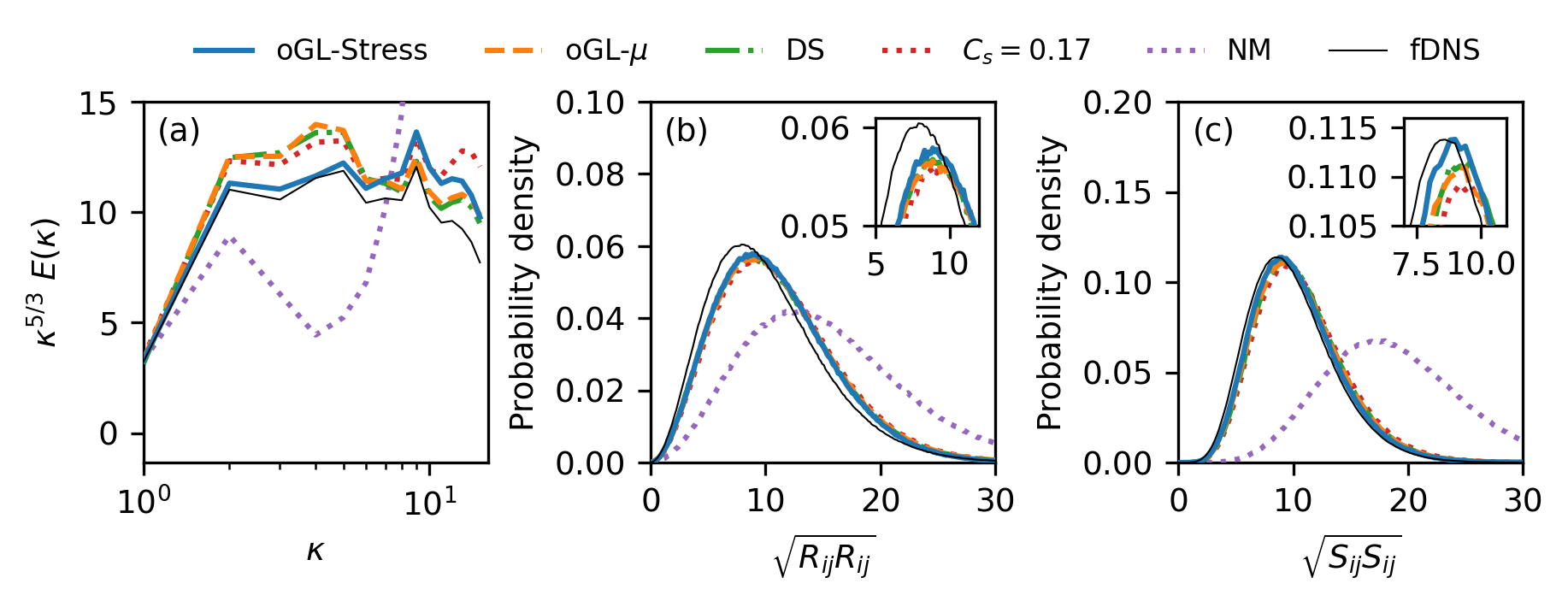}
    \caption{Comparison of NN-based models trained with oGL to the standard dynamic Smagorinsky model (DS), constant coefficient Smagorinsky with $C_s = 0.17$, no-model (NM), and filtered DNS (fDNS). (a) compensated kinetic energy spectra; (b) vorticity magnitude PDFs; (c) strain-rate magnitude PDFs.}
    \label{fig:32_oGL-NN_comp}
\end{figure}

The $\kappa^{-5/3}$ compensated kinetic energy spectra $E(\kappa)$, probability density functions (PDFs) of the resolved vorticity magnitude $\sqrt{\bar R_{ij}\bar R_{ij}}$, and PDFs of the resolved strain-rate magnitude $\sqrt{\bar S_{ij} \bar S_{ij}}$ from these simulations are shown in Fig.~\ref{fig:32_oGL-NN_comp}.
We also present some performance metrics in Table~\ref{tab:32_fhit_metrics} to enable a quantitative comparison.
The metrics used are the $L_2$ error in the resolved kinetic energy spectrum (normalized by the fDNS resolved kinetic energy),
\begin{equation}
    \varepsilon_{L2} = \frac{\int_0^{\kappa_{max}} (E_{LES}(\kappa) - E_{fDNS}(\kappa))^2\ d\kappa}{\int_0^{\kappa_{max}} E_{fDNS}(\kappa)^2\ d\kappa},
\end{equation}
the Wasserstein distance between the LES and fDNS vorticity magnitude PDFs $\varepsilon_{|R|}$, and the Wasserstein distance between the LES and fDNS strain-rate magnitude PDFs $\varepsilon_{|S|}$. All statistics were calculated over the period $t \in [100,\ 200]$.
\begin{table}
\caption{FHIT $L_2$ error in the resolved kinetic energy spectra $\varepsilon_{L_2}$, (compared to fDNS) and Wasserstein distances between the LES and DNS rotation-rate and strain-rate magnitude PDFs, $\varepsilon_{|R|}$ and $\varepsilon_{|S|}$, respectively.}
\label{tab:32_fhit_metrics}
\centering
\begin{tabular}{llrrr}
\toprule
Model & GIE
  & $\varepsilon_{L2}$ (\%)
  & $\varepsilon_{|R|} / 10^{-4}$
  & $\varepsilon_{|S|} / 10^{-4}$ \\
\midrule
No model     & --     & 41.9 & 34.5 & 49.2  \\
$C_s = 0.17$ & --     & 10.6 & 6.87 & 4.57  \\
DS           & --     & 11.8 & 5.54 & 2.52  \\
oGL-$\mu$    & Tensor & 12.0 & 5.84 & 3.13  \\
oGL-Stress   & Tensor & 3.23 & 4.01 & 0.939 \\
\bottomrule
\end{tabular}
\end{table}

As expected, the no-model simulations significantly over-predict the kinetic energy present at small scales compared to the filtered DNS (fDNS) due to the lack of sufficient dissipation. This is also demonstrated by the significantly smaller skewness of the vorticity and strain-rate PDFs.
All eddy-viscosity SGS models (including oGL-$\mu$) result in simulations with similar statistics.
This is expected, since oGL-$\mu$, dynamic Smagorinsky, and static Smagorinsky are all local-equilibrium eddy viscosity models and therefore share many of the same structural limitations; however, in contrast to the dynamic Smagorinsky model, \oGLmu recovers comparable results without averaging over the homogeneous directions of the flow.

There is a slight over-prediction of the kinetic energy in the inertial sub-range of wavenumbers (demonstrated by a roughly constant $\kappa^{5/3}E(\kappa)$ in the fDNS data), and the skewness and peak values of the PDFs are slightly under-predicted.
It is interesting that both dynamic eddy viscosity models (\oGLmu and dynamic Smagorinsky) predict the fall-off in $\kappa^{5/3}E(\kappa)$ at the highest resolved wavenumbers seen in the fDNS data, while the constant-coefficient Smagorinsky model predicts a roughly constant $\kappa^{5/3}E(\kappa)$ for $\kappa > 2$ (but also a slightly more accurate kinetic energy at larger scales).
The \oGLstress model, a more complex anisotropic closure, accurately predicts the resolved kinetic energy at the lowest wavenumbers of the spectra ($\kappa \leq 6$), at the cost of a slight buildup of kinetic energy at higher wavenumbers.
The PDFs using this model are also slightly more accurate, with lower values of skewness.
These observations are also reflected in the statistics shown in Table~\ref{tab:32_fhit_metrics}. 
\oGLstress has the lowest values of all three error metrics, outperforming the best classical model by a factor of 3.3 for $\varepsilon_{L2}$ and 2.7 for $\varepsilon_{|S|}$, which shows the benefit of being able to train a richer model class.

\subsection{Wall-resolved LES of a turbulent channel flow}
To illustrate the ability of oGL to optimize against the Germano identity and train stable models in a more challenging test case, we now move our attention to wall-resolved LES of turbulent channel flows.
Two channel flows are considered: first \citeauthor{Moser1999}'s \Ret~=~395 case\cite{Moser1999} (referred to as MKM395), and second, \citeauthor{Lee2015}'s \Ret~=~544 case\cite{Lee2015} (referred to as LM544).
The parameters of these cases (including domain size relative to the channel half-width $\delta$) are shown in Table~\ref{tab:channel_cases}. The simulations are adaptively forced to maintain a constant bulk velocity of $U_b = 1$ and use a fixed density of $\rho = 1$.
The Reynolds number definitions used are
\begin{equation}
    \mathrm{Re}_\tau = u_\tau \delta / \nu\quad\text{and}\quad \mathrm{Re}_b = U_b\delta / \nu,
\end{equation}
where $u_\tau = \sqrt{\tau_w/\rho}$ is the friction velocity at wall shear stress $\tau_w$ and density $\rho$.
LM544 is both at a higher Reynolds number and on a much larger domain.
\begin{table}[t]
\caption{Channel flow cases. Domain sizes $L_x$ and $L_z$ are given in terms of
the channel half-width $\delta$. Note that $\mathrm{Re}_b$ is not given in the reference paper for MKM395\cite{Moser1999}, so was calculated from the correlation\cite{Pope2000} $\mathrm{Re}_\tau = 0.09 (2\mathrm{Re_b})^{0.88}$.}
\label{tab:channel_cases}
\centering
\begin{tabular}{lrrccl}
\toprule
Case & \Ret & $\mathrm{Re}_b$ & $L_x/\delta$ & $L_z/\delta$ & Reference DNS \\
\midrule%\hline
MKM395 & 395 & 6,900 & $2\pi$ & $\pi$  & \citeauthor{Moser1999}~\cite{Moser1999} \\
LM544 & 544 & 10,000 & $8\pi$ & $3\pi$ & \citeauthor{Lee2015}~\cite{Lee2015} \\
\bottomrule
\end{tabular}
\end{table}

The LES grid details are shown in Table~\ref{tab:channel_grids}, with the normalized spacing (in wall units) calculated as 
\begin{equation}
    \Delta x_i^+ = \frac{\Delta x_i\ u_\tau}{\nu}.
\end{equation} 
Grid points are tanh-spaced in the $y$ direction and uniformly spaced in the $x$ and $z$ directions.
Both grids are representative of typical wall-resolved LES resolutions---these are set by the need to resolve the laminar sublayer in the wall-normal direction, and resolve near-wall flow structures with a characteristic streamwise length of approximately 400 wall-units and spanwise spacing of 100 wall-units\cite{Chapman1979}.
MKM395 therefore corresponds to a relatively fine wall-resolved LES ($20\times$ fewer cells than DNS per wall-normal plane), and the LM544 case a relatively coarse one ($34\times$ fewer cells than DNS per wall-normal plane).
It was not possible to carry out a direct grid coarsening from a DNS grid in the same way as the previous FHIT case, as both DNS and wall-resolved LES wall-normal spacings are fixed by the resolution requirements of the laminar sublayer. 
We therefore used the grid centerline spacing to calculate a representative coarsening from DNS simulations.

\begin{table}[t]
\caption{LES grids: number of wall-normal grid points $N_y$ and grid spacings in wall units, with $\Delta y^+_w$ and $\Delta y^+_c$ being the wall-normal spacing at the wall and centerline. The coarsening factors ($x \times y \times z$) are
relative to representative DNS spacings $\Delta x^+ = 10$, $\Delta y^+_c = 5$
and $\Delta z^+ = 5$.}
\label{tab:channel_grids}
\centering
\begin{tabular}{lcrrrrc}
\toprule
Case & $N_y$ & $\Delta x^+$ & $\Delta y_w^+$ & $\Delta y_c^+$ & $\Delta z^+$ & Coarsening \\
\midrule
MKM395 & $64$ & 50 & 0.40 & 37.0 & 19 & $5 \times 7.4 \times 4$ \\
LM544 & $128$ & 85 & 0.27 & 25.6 & 20 & $8.5 \times 5.1 \times 4$ \\
\bottomrule
\end{tabular}
\end{table}

For the turbulent channel flow, we focus on the \oGLmu model and the vector-GIE to demonstrate the ability of oGL to optimize over more complex objective functions (there are two sources of non-locality in the vector-GIE---filtering and the derivative---compared to only one in the tensor-GIE).
In our tests, the \oGLstress model performed very poorly in the channel flow---this is not unexpected, as adjusting dynamic anisotropic SGS models in wall-resolved LES is challenging and often requires modifications to the optimization technique (as in~\citeauthor{Morinishi2001}\cite{Morinishi2001}). 
We expect that improving upon this will require different model classes, which we do not investigate in this paper.
The oGL optimization problem was less well-conditioned in the channel flow than in FHIT.
The oGL simulations therefore required the RMSprop optimizer to make progress on reducing the objective function (we observed this with both the vector-GIE and tensor-GIE, and hypothesize that it is a result of the non-homogeneous nature of the turbulent channel flow). 
$\alpha_1$ in Eq.~\eqref{eq:decay} was set to decay by one order of magnitude over 10 convective time-units (CTUs), where $1\ \mathrm{CTU} = L_x/U_b$.

\begin{figure}[h!]
    \centering
    \includegraphics[width=0.8\linewidth]{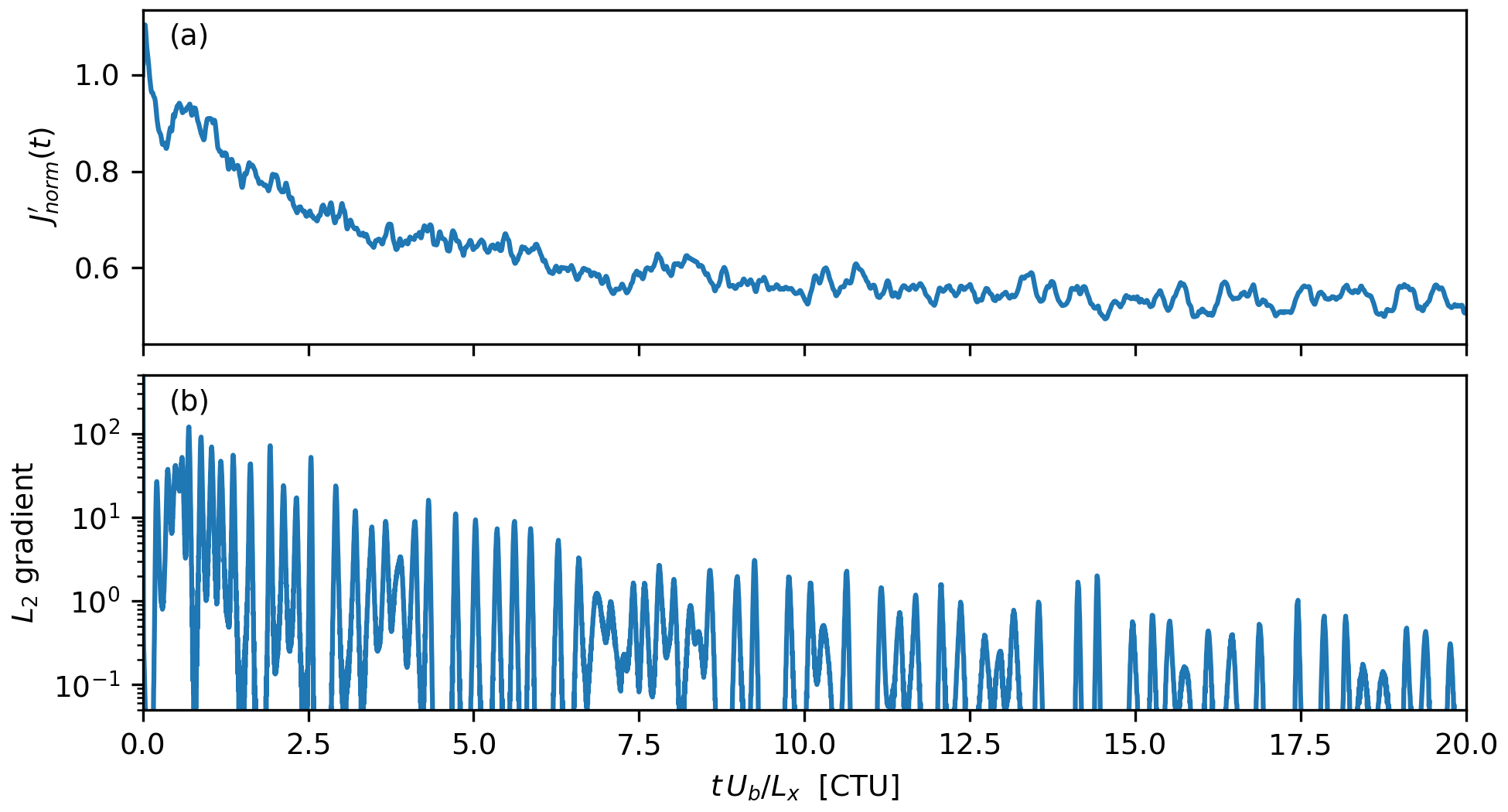}
    \caption{Training progress of the oGL-$\mu$ model with $H=25$ hidden units in LES of the LM544 turbulent channel flow case. (a) Normalized loss; (b) L2-norm of the oGL model gradient $\nabla_\theta J^\prime(t)$.}
    \label{fig:channel_loss}
\end{figure}

The \oGLmu model is able to significantly reduce the vector-GIE. 
This is shown in Fig.~\ref{fig:channel_loss} for the LM544 case, where the instantaneous vector-GIE estimate (Eq.~\eqref{eq:instant_div_loss}) is reduced by just over 40\%, and the instantaneous L2-norm of the model gradient is reduced by over two orders of magnitude.

All oGL-trained models resulted in stable closures without resorting to \emph{ad-hoc} clipping or limiting of the model output.
To check the \oGLmu model's consistency, two baseline SGS modeling approaches are considered: no-model LES and the dynamic Smagorinsky model (with the Smagorinsky coefficient given by the Lilly formula\cite{Lilly1992} with a numerator and denominator averaged over wall-parallel planes, as in Eq.~\eqref{eq:dyn_channel} and clipped to be positive).
The errors in the LES friction coefficients relative to the DNS value,
\begin{equation}
    \varepsilon_{C_f} = \frac{C_{f,LES} - C_{f,DNS}}{C_{f,DNS}}\quad\text{where}\quad C_f = \frac{\tau_w}{0.5\rho U_b^2},
\end{equation}
are shown in Table~\ref{tab:channel_cf}.
A range of different numbers of hidden units (from $H=10$ to $H=50$) are tested in MKM395; simulations for the LM544 case all used $H=25$ hidden units, but the \oGLmu model was trained using both the vector-GIE (Eq.~\eqref{eq:instant_div_loss}) and tensor-GIE (Eq.~\eqref{eq:instant_loss}).
\begin{table}[t]
\caption{LES friction coefficient error $\varepsilon_{C_f}$ relative to DNS:
$C_f = 6.55\times10^{-3}$ for MKM395\cite{Moser1999} and
$C_f = 5.91\times10^{-3}$ for LM544\cite{Lee2015}. H25 denotes 25 hidden units in the neural-network Eq.~\eqref{eq:nn_arch}.}
\label{tab:channel_cf}
\centering
\begin{tabular}{llrr}
\toprule
 & & \multicolumn{2}{c}{$\varepsilon_{C_f}$ (\%)} \\
\cline{3-4}
\\
Model & GIE & MKM395 & LM544 \\
\midrule
DS        & --     & $-2.3$ & $+5.6$  \\
NM        & --     & $+11.2$ & $+17.3$ \\
oGL-$\mu$-H10 & Vector & $-2.3$ & - \\
oGL-$\mu$-H25 & Vector & $-6.8$ & ${-5.0}$ \\
oGL-$\mu$-H50 & Vector & $-12.5$ & - \\
oGL-$\mu$-H25 & Tensor & - & ${+18.4}$ \\
\bottomrule
\end{tabular}
\end{table}

\begin{figure}
    \centering
    \includegraphics[width=0.95\linewidth]{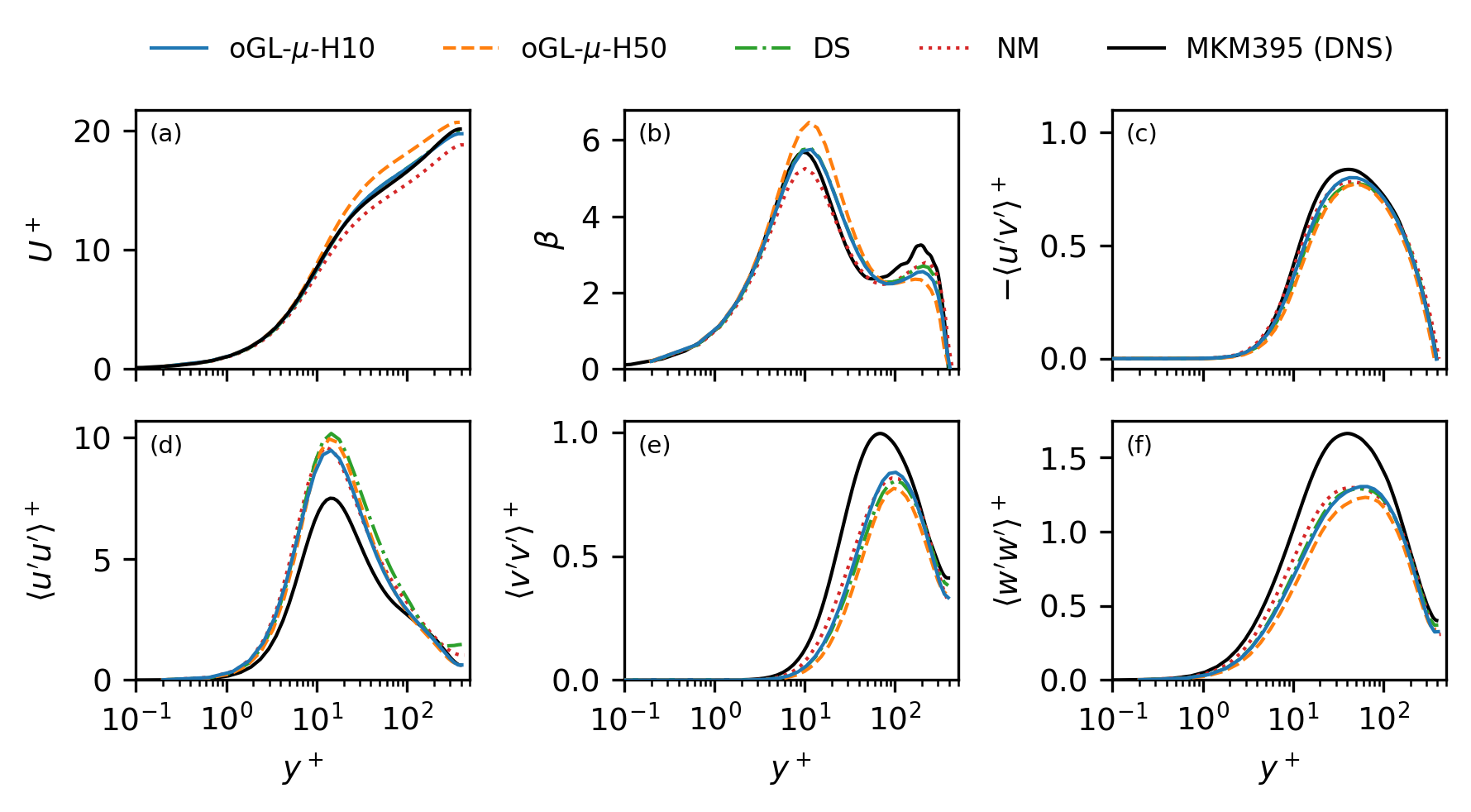}
    \caption{Time- and plane-averaged statistics for the MKM395 channel flow ($\mathrm{Re}_\tau = 395$) as a function of wall distance $y^+$:
    (a) mean streamwise velocity $U^+$;
    (b) log-law diagnostic function $\beta = y^+\,\partial U^+/\partial y^+$;
    (c) Reynolds shear stress $-\langle u'v' \rangle^+$;
    (d)--(f) streamwise, wall-normal and spanwise normal stresses $\langle u'u' \rangle^+$, $\langle v'v' \rangle^+$ and $\langle w'w' \rangle^+$.}
    \label{fig:MKM395}
\end{figure}

\begin{figure}[h!]
    \centering
    \includegraphics[width=0.99\linewidth]{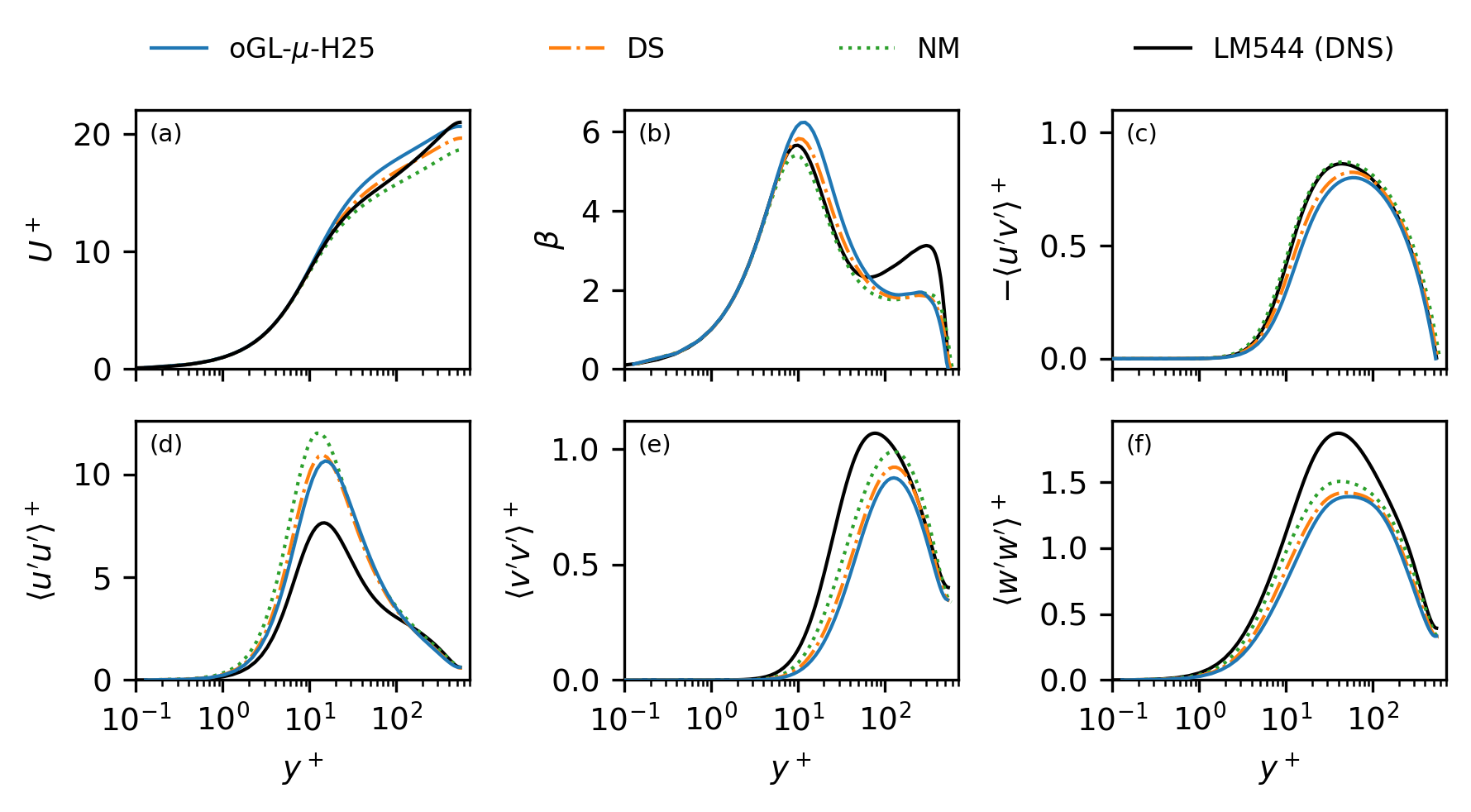}
    \caption{Time- and plane-averaged statistics for the LM544 channel flow ($\mathrm{Re}_\tau = 544$); panels (a)--(f) as in Fig.~\ref{fig:MKM395}.}
    \label{fig:LM544}
\end{figure}

The first- and second-order time-average statistics for the $H=10$ and $H=50$ LES simulations of MKM395 are shown in Fig.~\ref{fig:MKM395}, along with the corresponding statistics from the classical SGS models tested and the reference DNS\cite{Moser1999}.
Figure~\ref{fig:MKM395}a shows the normalized streamwise velocity $U^+ = \langle u \rangle / u_\tau$ (with $\langle \cdot \rangle$ denoting averaging in time and the homogeneous directions), Fig.~\ref{fig:MKM395}b shows the log-law diagnostic function $\beta = y^+\ \partial U^+ / \partial y^+$, and Fig.~\ref{fig:MKM395}c--f show the normalized Reynolds stresses $\langle u'_i u'_j \rangle^+ = \langle u'_i u'_j \rangle / u^2_\tau$, where $u'_i = u_i - \langle u_i \rangle$ and $u_1 = u$, $u_2 = v$, and $u_3 = w$ (i.e., the streamwise, wall-normal, and spanwise velocities).
There is a large overprediction of $C_f$ for the no-model simulations, and an underpredicted velocity in the logarithmic layer (which is weak at this \Ret), indicating a lack of subgrid-scale dissipation.
The dynamic Smagorinsky model is, by comparison, quite accurate.
All models, including no-model and dynamic Smagorinsky, overpredict the peak streamwise fluctuation and underpredict the wall-normal and spanwise fluctuations (Fig.~\ref{fig:MKM395}d--f, and Fig.~\ref{fig:LM544} for LM544). 
This is a known limitation of scalar eddy-viscosity closures, not of the optimization method.

An interesting aspect of the oGL MKM395 results is that the error increases with an increasing number of hidden units.
With $H=10$, the simulation's first-order statistics (Fig.~\ref{fig:MKM395}a~and~b) are almost indistinguishable from the dynamic Smagorinsky LES.
In terms of velocity fluctuations, oGL-$\mu$-H10 has a smaller overprediction of the peak streamwise velocity fluctuation in Fig.~\ref{fig:MKM395}d and a larger wall-normal velocity fluctuation in Fig.~\ref{fig:MKM395}e.
With $H=50$, there is a significant log-layer mismatch beyond $y^+ = 10$. The further reduced wall-normal velocity fluctuations in Fig.~\ref{fig:MKM395}e point to this being due to increased SGS dissipation.
Examining the model's normalized loss and mean output in Table~\ref{tab:H_stats}, increasing $H$ reduces the loss and increases the activity of the model (both in terms of mean value and variation with different inputs).
A lower Germano identity error therefore does not guarantee a more accurate solution, and the network width acts as a modeling parameter that oGL does not itself determine.
\begin{table}[t]
\caption{Mean normalized loss $J'/J'(t_0)$ over the last 100 CTUs of the \oGLmu MKM395 simulations and model output $h$ pointwise (i.e., not volume-weighted) mean and standard deviation. A fixed coefficient Smagorinsky model with $C_s = 0.10$ would have $h(\cdot; \theta) = 0.01$ everywhere.}
\label{tab:H_stats}
\centering
\begin{tabular}{lrrr}
\toprule
$H$ & $\langle J'_{norm}(t) \rangle$ & $h(\bar q; \theta)$ mean & $h(\bar q; \theta)$ standard deviation \\
\midrule
10 & 0.832 & $0.0049$ & $0.0048$ \\
25 & 0.667 & $0.0090$ & $0.0090$\\
50 & 0.546 & $0.0166$ & $0.0164$\\
\bottomrule
\end{tabular}
\end{table}

This observation is similar to the failure mode observed by \citeauthor{Novati2021}\cite{Novati2021}, where including the Germano identity in a reinforcement learning (RL) reward function (alongside reference DNS data) resulted in the ML-SGS being over-dissipative because smoothing the flow field makes the Germano identity easier to satisfy.
Table~\ref{tab:H_stats} shows that this can be ameliorated with sufficiently simple networks and ML-SGS model inputs.
Critically, for a given network width, we have not observed oGL resulting in an unbounded growth of the SGS dissipation. 

The corresponding plot to Fig.~\ref{fig:MKM395} for LM544 is shown in Fig.~\ref{fig:LM544}.
The results are consistent with the lower \Ret~case---with $H=25$, there is a slight underprediction of $C_f$ (see Table~\ref{tab:channel_cf}) and overprediction of the velocity in the log-law region (offset by dynamic Smagorinsky underpredicting the velocity in the wake region above $y^+ \approx 150$).

From Table~\ref{tab:channel_cf}, it can also be seen that using the vector-GIE resulted in a significantly better performing model than the tensor-GIE, whose $C_f$ error ($+18.4\%$) is no better than the no-model simulation ($+17.3\%$).
We hypothesize that this is because the vector-GIE is more closely tied to the true SGS forcing\cite{Toosi2021}, and is able to optimize the model parameters such that fitting errors in the near-wall region affect the SGS forcing less.

We close our discussion of the channel flow results by highlighting that there is a fundamental limit on how coarse a grid can be used with oGL (or any method based on the Germano identity)---the method can only learn an SGS closure from the resolved scales, so if important flow structures are not captured on the LES grid, oGL will not be successful.
To illustrate this, we carried out new simulations of LM544 with $\Delta z^+ = 80$---this is much too coarse to capture the near-wall streaks\cite{Chapman1979} which have a characteristic spacing of $\Delta z^+ = 100$.
In these very coarse cases, all simulations (no-model, dynamic Smagorinsky, and oGL-$\mu$-H25) significantly underpredicted $C_f$ by around 30\%.

\section{Conclusion}
This paper has presented online Germano learning (oGL), a new method for training LES SGS closure models without high-fidelity reference data, and has demonstrated its computational feasibility in LES of forced homogeneous isotropic turbulence and wall-resolved channel flow.
oGL works by optimizing the SGS model parameters online to minimize the time-average of the Germano identity error, calculated from the resolved velocity field.
While the primary motivation for developing this method is data-free optimization of neural-network based SGS models, the models trained using oGL can be viewed as being stabilized through conditional averaging over their inputs in the same way that one would average the numerator and denominator of the Lilly formula over homogeneous directions when using the classical dynamic Smagorinsky model.

The new approach is applied to LES of two classes of flows: forced homogeneous isotropic turbulence (FHIT) at $\mathrm{Re}_\lambda = 200$, and wall-resolved simulations of turbulent channel flows at $\mathrm{Re}_{\tau} = 395$ and 544.
The closures in these cases are SGS models with neural-network Smagorinsky coefficients (or equivalent in the anisotropic case).
oGL is used in conjunction with tensor-level Germano identity loss functions (the classical Germano identity), and a vector-level Germano identity loss function\cite{Morinishi2002} that is more closely tied to the modeling residual in the Navier--Stokes equations\cite{Toosi2021} (channel flow only) to optimize the neural-network parameters.
In all cases tested, the oGL-trained SGS models were stable without \emph{ad-hoc} clipping of the SGS dissipation, which is consistent with the conditional averaging over the model inputs being sufficient to stabilize the closure.

In the FHIT simulations, the oGL-trained eddy viscosity model has a similar performance to the dynamic Smagorinsky model, and the oGL-trained anisotropic stress model can significantly improve the prediction of the kinetic energy spectrum (particularly the amount of energy in the inertial range) and slightly improve probability density functions of the velocity gradients.
In the turbulent channel flow LES, the oGL-trained eddy viscosity model is broadly consistent with the standard dynamic Smagorinsky model.
In the lower Reynolds number case, we show that increasing the network size reduces the Germano identity error but not the error in the friction coefficient, so a lower Germano error does not guarantee a more accurate solution.
In the higher Reynolds number case, we show that using oGL with a vector-level Germano identity (rather than the usual tensor-level identity) was necessary to train a model that does not adversely affect predictions.
Taken together, these results indicate that the network width acts as a modeling parameter that oGL does not itself determine. Future work will need to focus on understanding the regularization effect of changing the network width and either establishing a range of widths where the results are insensitive to this or developing ways of eliminating this sensitivity.

Two limitations should be noted. Firstly, the Reynolds stress errors in the channel flow are shared by all of the scalar eddy-viscosity closures tested, including dynamic Smagorinsky, and so reflect the model class rather than the optimization method; identifying a model class that improves on them in wall-resolved flow is left for future work. 
Secondly, like any method that learns from the resolved scales, oGL cannot recover a closure when the grid is too coarse to capture dynamically important near-wall structures.

There is broad scope for building on this paper with further development of oGL.
There is no guarantee that the scale-similar non-dimensionalization used for the neural-network inputs in this work is the most effective approach, even with current model architectures. Future work should investigate this and assess whether alternative inputs that include information on the relative scale of local flow features and grid sizes can improve predictions.
The generalization of oGL-trained models to unseen flows can also be explored, although, given that oGL does not require training data, this is less critical for the general utility of the approach than it is for purely data-driven neural-network modeling approaches.
In addition, since the publication of the original dynamic SGS modeling approach, there have been many developments, including dynamic SGS kinetic energy transport equations\cite{Ghosal1995} that enable the closure to move past the local-equilibrium assumption, more rigorously formulated anisotropic SGS models\cite{MARSTORP2009}, and Germano-identity-based wall models\cite{Park2014}.
The oGL method provides a platform to integrate these existing methods with current advances in machine learning, and to extend data-free learning of closures from local expressions for the SGS stress to richer modeling frameworks and wall-bounded flows of engineering interest.

\section*{Acknowledgments}
This work was supported by the NSF--EPSRC grant ``CBET-EPSRC: Deep Learning Closure Models for Large-Eddy Simulation of Unsteady Aerodynamics" under EPSRC grant reference EP/X031640/1 and NSF Award CBET-2215472. The authors gratefully acknowledge computational time on resources supported by the University of Notre Dame Center for Research Computing (CRC).

\section*{Data Availability}
The data that support the findings of this study are available from the corresponding author upon reasonable request.

\bibliographystyle{unsrtnat}
\bibliography{refs}

\end{document}